\documentclass[journal]{IEEEtran}
\usepackage[utf8]{inputenc}
\usepackage{amsmath,amssymb,amsthm,mathtools}
\usepackage{booktabs,tabularx,array,microtype,xcolor,graphicx}
\usepackage{algorithm}
\usepackage[noend]{algpseudocode}
\usepackage{placeins}
\usepackage{tikz,pgfplots}
\usetikzlibrary{arrows.meta,positioning,calc,fit}
\usepgfplotslibrary{groupplots}
\pgfplotsset{compat=1.18}
\usepackage{cite}
\usepackage[hidelinks]{hyperref}

\newcolumntype{Y}{>{\raggedright\arraybackslash}X}
\allowdisplaybreaks[1]

\newcommand{\R}{\mathbb R}
\newcommand{\C}{\mathcal C}
\newcommand{\X}{\mathcal X}
\newcommand{\Id}{\mathrm I}
\newcommand{\one}{\mathbf 1}
\newcommand{\diag}{\operatorname{diag}}
\newcommand{\dist}{\operatorname{dist}}
\newcommand{\norm}[1]{\lVert#1\rVert}

\newcommand{\ip}[2]{\langle#1,#2\rangle}
\newcommand{\proj}{\Pi_{\C}}
\newcommand{\pos}[1]{[#1]_+}
\newcommand{\Pos}[1]{\left[#1\right]_+}
\newcommand{\xh}{\hat x}
\newcommand{\xs}{x^\star}
\newcommand{\gs}{g^\star}
\newcommand{\NC}{\partial\iota_{\C}}
\newcommand{\iotap}{\iota_+}
\newcommand{\mFY}{\ell}
\newcommand{\mQ}{\ell^{\mathrm Q}}
\newcommand{\Ls}{\mathcal L}
\newcommand{\xref}{x^{\mathrm{ref}}}
\newcommand{\qbar}{\bar q}

\newcommand{\bx}{\mathbf x}
\newcommand{\bxh}{\hat{\mathbf x}}
\newcommand{\bxs}{\mathbf x^\star}
\newcommand{\bgs}{\mathbf g^\star_\lambda}

\definecolor{pend}{RGB}{160,70,0}

\DeclareRobustCommand{\gkhb}{Greedy\nobreakdash-KHB}
\DeclareRobustCommand{\mzone}{MaGeZ\nobreakdash-1}
\DeclareRobustCommand{\mztwo}{MaGeZ\nobreakdash-2}

\definecolor{cA}{RGB}{0,114,178}
\definecolor{cB}{RGB}{213,94,0}
\definecolor{cC}{RGB}{0,158,115}
\definecolor{cE}{RGB}{90,90,90}
\newcommand{\mP}{\ell^{\Pi}}

\newtheorem{theorem}{Theorem}[section]

\newtheorem{lemma}[theorem]{Lemma}
\newtheorem{corollary}[theorem]{Corollary}
\theoremstyle{definition}
\newtheorem{definition}[theorem]{Definition}
\newtheorem{assumption}[theorem]{Assumption}
\theoremstyle{remark}

\hypersetup{pdftitle={Greedy Learning to Optimize for PET Reconstruction},
pdfauthor={Patrick Fahy, Mohammad Golbabaee, \v{Z}eljko Kereta, Matthias J. Ehrhardt}}

\title{Greedy Learning to Optimize for PET Reconstruction}
\author{Patrick Fahy, Mohammad Golbabaee, \v{Z}eljko Kereta, and Matthias J.~Ehrhardt%
\thanks{P. Fahy is supported by a scholarship from the EPSRC Centre for Doctoral Training in Statistical Applied Mathematics at Bath (SAMBa), under the project EP/S022945/1. M. J. Ehrhardt acknowledges support from the EPSRC (EP/T026693/1, EP/V026259/1, EP/Y037286/1) and the European Union Horizon 2020 research and innovation programme under the Marie Sk\l{}odowska-Curie grant agreement REMODEL. M. Golbabaee acknowledges support from EPSRC grant EP/X001091/1. \v{Z}. Kereta acknowledges support from EPSRC grant EP/X010740/1. (Corresponding author: Patrick Fahy.)}%
\thanks{P. Fahy (e-mail: \texttt{pf341@bath.ac.uk}) and M. J. Ehrhardt are with the Department of Mathematical Sciences, University of Bath, Bath, BA2 7AY, UK.}%
\thanks{M. Golbabaee is with the School of Engineering Mathematics and Technology, University of Bristol, Bristol, BS8 1TW, UK.}%
\thanks{\v{Z}. Kereta is with the Department of Computer Science, University College London, London, WC1E 6BT, UK.}}

\begin{document}
\maketitle

\begin{abstract}
Preconditioned stochastic variance-reduced gradient methods are fast algorithms for penalized-likelihood reconstruction in positron emission tomography (PET), but their preconditioners and step sizes are chosen by hand and need not be optimal. We instead learn iteration-dependent preconditioners from data. Training them using unrolling requires backpropagation through all iterations. Its memory grows with the number of iterations, which makes training over hundreds of iterations infeasible for three-dimensional PET. Greedy learning-to-optimize avoids this by learning the parameters one iteration at a time, with memory independent of the number of iterations, but has so far been limited to deterministic methods on smooth problems. We extend it to stochastic methods with convex constraints, such as nonnegativity. A Fenchel--Young loss makes the training problem of each iteration convex, and we prove that the training iterates converge linearly to the minimizers of the training problems, up to the accuracy of the reference solutions. We train on data simulated with the geometry of the Positrigo NeuroLF brain scanner and test on six phantom data sets from the PET Rapid Image Reconstruction Challenges (PETRIC1 and PETRIC2). To reach the same accuracy, the thresholds of the challenges, the learned method needs $2$ to $5$ times fewer epochs, and about $2$ to $3.5$ times less time, than the winner of PETRIC2.
\end{abstract}


\section{Introduction}\label{sec:intro}

\IEEEPARstart{M}{any} state-of-the-art algorithms in positron emission tomography (PET) compute maximum a posteriori (MAP) estimates \cite{ahn2015,teoh2015}, solving the penalized negative log-likelihood problem
\begin{equation}\label{eq:intro}
\begin{aligned}
&\min_{x\ge0}\ f(x):=D(x)+\beta S(x),\\
&D(x)=\sum_b\bigl((Ax+r)_b-y_b\log(Ax+r)_b\bigr).
\end{aligned}
\end{equation}
PET images the distribution of a radiotracer from coincidences recorded by rings of detectors. With the measured counts $y$, a linear forward operator $A$ with nonnegative entries, and a nonnegative background term $r$ for scattered and random coincidences, the expected data are $Ax+r$. Here $\X=\R^d$ is the Euclidean space of images, whose $d$ voxels are those in the field of view (FOV) of the scanner. Since the counts are Poisson distributed, $D$ is the Kullback--Leibler divergence $\operatorname{KL}(y\,\|\,Ax+r)$ up to a constant independent of $x$. The function $S$ is a regularizer with weight $\beta>0$. As the regularizer we use the relative difference prior (RDP) \cite{nuyts2002}, as in the PET Rapid Image Reconstruction Challenges PETRIC1 and PETRIC2 \cite{dacosta2026,petric2wiki}. This is a large-scale convex optimization problem with constraints: a scan has tens of millions of measurements or more, reconstructions have millions of voxels, and evaluation of $A$ and its adjoint are expensive.

For $S=0$, a classical algorithm is maximum-likelihood expectation-maximization (MLEM) \cite{shepp1982,lange1984}, which is multiplicative and keeps the iterates nonnegative without a projection. It is equivalent to gradient descent on the data term with a diagonal preconditioner and step size $1$ \cite{kaufman1987}. Ordered subsets EM (OSEM) \cite{hudson1994} accelerates it by using one subset of the data per update, but loses convergence guarantees. For a nonzero regularizer, block sequential regularized expectation-maximization (BSREM) \cite{depierro2001,ahn2003} keeps this acceleration and restores convergence with decreasing step sizes. Tsai et al.~\cite{tsai2018} accelerate the quasi-Newton method L-BFGS-B with a diagonal preconditioner. Stochastic variance-reduced gradient methods, such as SVRG~\cite{johnson2013} and SAGA~\cite{defazio2014}, construct low-variance gradient estimates using historical gradient information and have been adapted for PET reconstruction~\cite{kereta2021,twyman2023}. The stochastic primal-dual hybrid gradient method (SPDHG) \cite{chambolle2018spdhg,ehrhardt2019spdhg} is a subset-based alternative that converges with constant step sizes and also handles nonsmooth priors.

The PETRIC challenges rank algorithms by how quickly they reach an approximate minimizer of~\eqref{eq:intro} to within fixed tolerances. The MaGeZ team won PETRIC1 with SVRG and a diagonal preconditioner that accounts for the prior \cite{ehrhardt2025magez}. We call their submission ALG2 \cite{magezcode} \mzone{}. Another team won PETRIC2 with a tuned version of the MaGeZ team's submission ALG1 \cite{speedycode}, which we call \mztwo{}.

\begin{figure*}[t]
\centering
\newsavebox{\figstackgt}\newsavebox{\figstacksino}%
\sbox{\figstackgt}{\begin{tikzpicture}\node[inner sep=0pt, draw=white, line width=0.5pt] at (2.2mm,2.2mm) {\includegraphics[height=8.8mm]{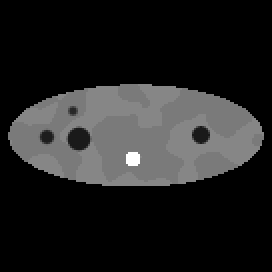}};\node[inner sep=0pt, draw=white, line width=0.5pt] at (1.1mm,1.1mm) {\includegraphics[height=8.8mm]{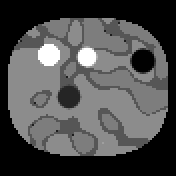}};\node[inner sep=0pt, draw=white, line width=0.5pt] at (0mm,0mm) {\includegraphics[height=8.8mm]{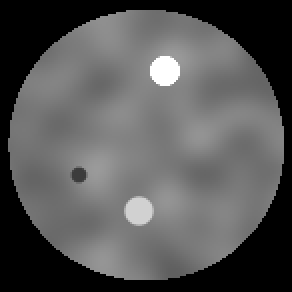}};\end{tikzpicture}}%
\sbox{\figstacksino}{\begin{tikzpicture}\node[inner sep=0pt, draw=white, line width=0.5pt] at (2.2mm,2.2mm) {\includegraphics[height=8.8mm]{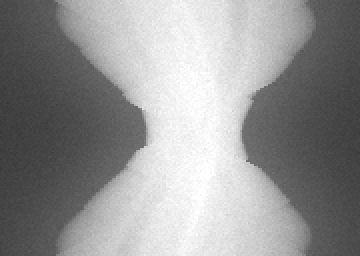}};\node[inner sep=0pt, draw=white, line width=0.5pt] at (1.1mm,1.1mm) {\includegraphics[height=8.8mm]{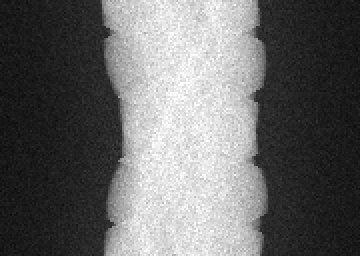}};\node[inner sep=0pt, draw=white, line width=0.5pt] at (0mm,0mm) {\includegraphics[height=8.8mm]{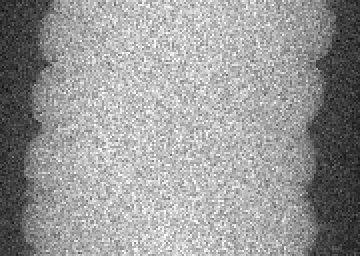}};\end{tikzpicture}}%
\begin{tikzpicture}[font=\footnotesize, >={Stealth[length=2mm]},
  box/.style={draw, rounded corners=2pt, align=center, inner sep=3pt, minimum height=12mm},
  stage/.style={box, fill=cA!8},
  lab/.style={font=\scriptsize, align=center}]
\node[box, fill=cE!10] (data) {\usebox{\figstackgt}\,\usebox{\figstacksino}\\[0.7mm] functions $F_j$\\ initial images $x_{j,0}$\\ approx.\ minimizers $\xh_j$};
\node[stage, right=8mm of data] (s0) {iteration $0$\\  $\theta_0\approx\arg\min\Ls_0$};
\node[stage, right=11mm of s0] (s1) {iteration $1$\\  $\theta_1\approx\arg\min\Ls_1$};
\node[stage, right=5mm of s1] (s2) {iteration $2$\\  $\theta_2\approx\arg\min\Ls_2$};
\node[right=5mm of s2] (dots) {$\cdots$};
\draw[->] (s0) -- node[above, lab] {advance} (s1);
\draw[->] (s1) -- (s2);
\draw[->] (s2) -- (dots);
\node[draw, dashed, rounded corners=3pt, inner sep=2mm, fit=(s0)(dots)] (train) {};
\draw[->] (data) -- (train.west |- data);
\node[lab, above=0.5mm of train] {training on simulated problems (Algorithm~\ref{alg:train})};
\node[box, fill=cA!8, below=14mm of train] (learned) {learned method (Algorithm~\ref{alg:test})\\ $x_{k+1}=\pos{x_k-M_k\theta_k}$};
\node[box, fill=cC!12, left=9mm of learned] (scan) {\includegraphics[height=11mm]{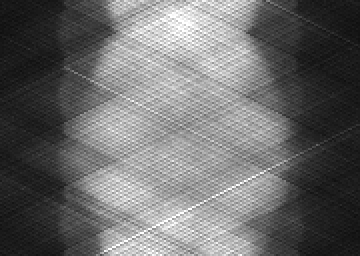}\\[0.7mm] measured scan};
\node[box, fill=cE!10, right=9mm of learned] (out) {\includegraphics[height=11mm]{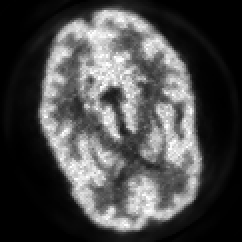}\\[0.7mm] reconstructed\\ image};
\draw[->] (scan) -- (learned);
\draw[->] (learned) -- (out);
\draw[->, dashed] (train) -- node[right, lab] {learned parameters $\theta_0,\theta_1,\dots$} (learned);
\end{tikzpicture}
\caption{Overview. Training (top) runs $K$ iterations, not selected a priori, on simulated problems. At each iteration the iterates of all problems are fixed, the parameters $\theta_k$ are computed by minimizing a convex training loss $\Ls_k$, and the iterates are advanced with them. The learned sequence defines the learned method, which is applied to measured scans, starting from the smoothed OSEM image $x_0$ (bottom). The images show the ground-truth activities and the simulated sinograms of three training problems (Fig.~\ref{fig:generator}), the measured sinogram of the PETRIC1 Hoffman scan, with all sinograms summed along the scanner axis, and the reconstruction of \gkhb{} from it after $25$\,s (Fig.~\ref{fig:recons}).}
\label{fig:overview}
\end{figure*}
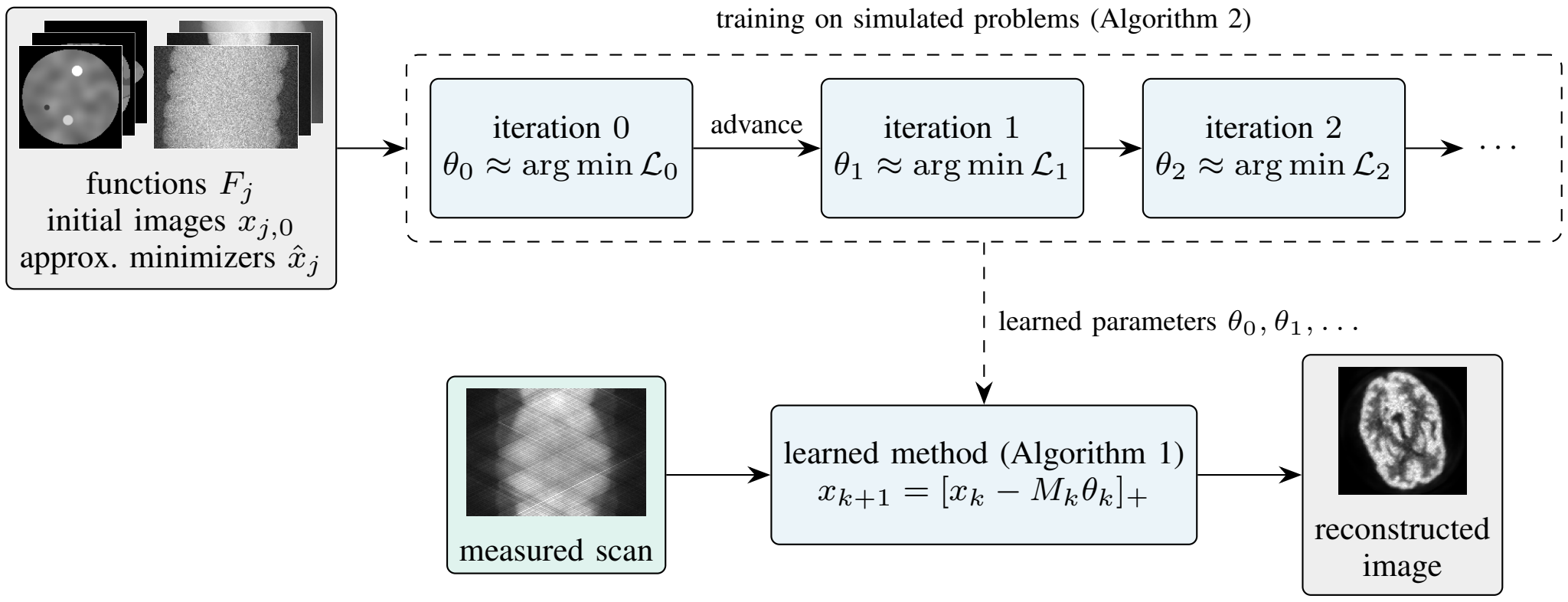

These methods use preconditioners and step sizes that are tuned by hand, change with the iteration, and are designed to work on every scanner in the challenges. We instead consider a single scanner, which reconstructs many scans of a similar kind, and learn an algorithm for that scanner alone. Learning optimization algorithms from data is the aim of learning-to-optimize (L2O) \cite{andrychowicz2016,chen2022l2o}, but training by backpropagation through unrolled iterations \cite{gregor2010,monga2021} needs memory that grows linearly with their number. Optimization often takes hundreds of iterations, and training over that many is infeasible for three-dimensional PET \cite{corda2022} due to memory constraints. Greedy learning-to-optimize \cite{fahy2024greedy} avoids unrolling by learning the parameters one iteration at a time. Its memory is therefore independent of the number of iterations, which need not be fixed in advance but can be set by a stopping criterion, and it comes with convergence guarantees on the training problems for deterministic algorithms on smooth problems. In this work we consider stochastic gradient methods with convex constraints and show their applicability to three-dimensional PET imaging. In particular, our contributions are:
\begin{enumerate}[\setlength{\IEEElabelindent}{0pt}]
\item \textbf{Greedy learning for stochastic optimization} (Sections~\ref{sec:stage} and~\ref{sec:guarantees}). We extend greedy learning~\cite{fahy2024greedy} to stochastic methods and to the nonnegativity constraint. No learned step increases the training error, including the steps with subset gradients. Hence, if the learned steps are no worse than gradient steps at the iterations where the full gradient is computed, we prove that the training iterates converge linearly to the minimizers, up to the accuracy of the reference solutions.
\item \textbf{Convex training losses} (Sections~\ref{sec:stage}--\ref{sec:fy}). Clipping at zero makes the natural loss of each iteration nonconvex. We use the Fenchel--Young loss \cite{blondel2019proj,blondel2020fy,wangbenning2023} instead and show that it keeps the linear rate of the smooth case (Theorem~\ref{thm:rate}), by an argument that does not carry over to the quadratic loss (Appendix~\ref{app:rate}). The construction holds for the projection onto any closed convex set.
\item \textbf{A cheap learned update} (Section~\ref{sec:design}). The learned method uses the stochastic gradients of \mztwo{}. At each iteration it applies a learned scalar to the gradient and learned $3\times3\times3$ convolutions to three further directions: the gradient with the preconditioner of \mztwo{}, the gradient with the preconditioner of MLEM, and the momentum. It has $19$ parameters per iteration. We call the method \gkhb{}, for Greedy Kernel Heavy Ball.
\item \textbf{Faster reconstruction} (Section~\ref{sec:exp}). For the Positrigo NeuroLF brain scanner, we train on simulated data. On six test scans from the PETRIC1 and PETRIC2 challenges, the learned method meets the challenge thresholds with $2.3$ to $4.8$ times fewer epochs than \mztwo{}, the PETRIC2 winner, in $1.8$ to $3.5$ times less time.
\end{enumerate}
Figure~\ref{fig:overview} summarizes the approach.

\paragraph*{Learning to optimize} In inverse problems, learned optimization algorithms for variational objectives obtain convergence guarantees by restricting the learned updates to convergent regions \cite{banert2020,banert2024,tan2023md}, or by safeguarding, which falls back to a classical method when a check fails \cite{heaton2023}; generalization bounds on unseen problems also exist \cite{sucker2025,sambharya2025data}. Greedy learning \cite{fahy2024greedy} instead obtains guarantees on the training problems from the training procedure, without restricting the parametrization.

\paragraph*{Learning the reconstruction} Most learned methods for inverse problems learn the reconstruction itself \cite{arridge2019,mukherjee2023}: unrolled networks \cite{gregor2010,adler2018lpd,monga2021}, plug-and-play methods \cite{venkatakrishnan2013} and learned regularizers modify or replace the variational problem, so their output is not the minimizer of a prescribed objective. L2O methods, like ours, instead learn an optimization algorithm for a fixed variational problem: the minimizer is unchanged, and learning affects only how quickly it is reached. We take this approach because the objective~\eqref{eq:intro} is prescribed, as in clinical penalized-likelihood reconstruction and in the PETRIC challenges.

\paragraph*{Learning in PET reconstruction} Learned PET reconstruction, reviewed in \cite{reader2021}, often learns the reconstruction itself: direct maps from data to images \cite{haggstrom2019}, unrolled methods with learned regularizers or denoisers \cite{mehranian2021,lim2020}, and trained end-to-end or iteration-by-iteration to limit memory \cite{corda2022}. None of them computes the minimizer of~\eqref{eq:intro}, and the algorithms that do, discussed above, are designed by hand.

\paragraph*{Notation} For vectors $u$ and $v$ of the same length, in image or data space, $u\odot v$ and $u/v$ denote the elementwise product and quotient, powers such as $u^2$ are also taken elementwise, and inequalities such as $u\ge0$ and $u>0$ hold elementwise. The voxels of the three-dimensional image grid in the FOV are indexed by $p=1,\dots,d$, so that an image $x\in\X$ has entries $x_p$. For $v\in\X$, $\diag(v)$ is the diagonal matrix with diagonal $v$. For a square matrix $M$, $\diag(M)$ is the vector of its diagonal entries. The function $\iotap$ is the indicator of the set $\C=\{x\in\X:x\ge0\}$ of nonnegative images, zero on $\C$ and $+\infty$ otherwise. The clipping $\pos x=\max(x,0)$ is the proximal operator of $\iotap$, and is elementwise, and $\one$ is the vector of ones.

\section{Problem and baseline}\label{sec:setting}
\subsection{Reconstruction problems}\label{sec:problem}
We assume a training data set of $N$ scans, indexed by $j=1,\dots,N$. Scan $j$ consists of the counts $y_j$, the forward operator $A_j$ and the background term $r_j$, and corresponds to a training problem of the form~\eqref{eq:intro},
\begin{equation}\label{eq:pet}
\min_{x\in\X} F_j(x):=f_j(x)+\iotap(x),\qquad f_j=D_j+\beta_jS_j,
\end{equation}
where $D_j$ is the negative Poisson log-likelihood, and $S_j$ is the RDP regularizer defined below, with weight $\beta_j>0$ and data-dependent $\kappa_j$. The training problems may differ, for example, in the object, its attenuation, the counts and the regularization strength. We drop the index $j$ when a statement concerns a single problem. All training problems share the image grid and the FOV, and hence $\X$. Since $\X$ contains only voxels in the FOV, the sensitivity image $a=A^\top\one$ is positive. We assume that $r_b>0$ whenever $y_b>0$. Then the data term $D$ is convex on $\C$ and smooth on a neighborhood of $\C$ \cite{ahn2003}.

The convex regularizer $S$ is the smoothed relative difference prior \cite{nuyts2002}, given by
\begin{equation}\label{eq:rdp}
S(x) = \frac12\sum_{p}\sum_{q\in\mathcal N_p}w_{pq}\,\kappa_p\kappa_q\,\frac{(x_p-x_q)^2}{x_p+x_q+\gamma\lvert x_p-x_q\rvert+\epsilon},
\end{equation}
where $\mathcal N_p$ are the neighbors of voxel $p$, $w_{pq}>0$ are weights, $\gamma\ge0$, the voxelwise weights $\kappa$ adapt the strength of the penalty to the local curvature of the likelihood, so that a point source is blurred by approximately the same amount everywhere in the image \cite{fessler1996,tsai2019}, and $\epsilon>0$ makes $S$ twice continuously differentiable on a neighborhood of $\C$ \cite{ehrhardt2025magez}. We compute $\kappa$ and $\epsilon$ from an OSEM reconstruction as in the PETRIC challenges~\cite{dacosta2026}, $\kappa$ by a variant of the method of~\cite{tsai2019}, so they differ between problems, whereas $w$ depends only on the scanner.

Stochastic methods decompose the objective function into $n$ parts, so that $D=\sum_{i=1}^nD^{(i)}$. We write $f=\frac1n\sum_{i=1}^nf^{(i)}$ with $f^{(i)}=nD^{(i)}+\beta S$, so that $\nabla f^{(i)}$ is an unbiased estimate of $\nabla f$ when the subset $i$ is drawn uniformly at random.

\subsection{The baselines: \texorpdfstring{\mzone{} and \mztwo{}}{MaGeZ-1 and MaGeZ-2}}\label{sec:baseline}
\mzone{}, the submission ALG2 of the MaGeZ team to PETRIC1 \cite{ehrhardt2025magez,magezcode}, is a preconditioned stochastic variance-reduced gradient (SVRG) method \cite{johnson2013}. \mztwo{} is the same method with the hyperparameters of the winner of PETRIC2 \cite{speedycode}. We describe their common update first, and then their published settings on the NeuroLF data; Section~\ref{sec:protocol} gives the initial images we use in the experiments.

\paragraph*{Preconditioner} For an image $\bar x\ge0$, let $\bar x_{\mathrm s}$ be $\bar x$ smoothed by a Gaussian of $5$\,mm full width at half maximum (FWHM), and let $h=\diag\nabla^2(\beta S)(\bar x_{\mathrm s})$ be the diagonal of the Hessian of the regularizer at $\bar x_{\mathrm s}$. The diagonal preconditioner has diagonal entries given by
\begin{equation}\label{eq:magez}
P(\bar x)=\frac{\bar x}{a+\alpha\,\bar x\odot h},
\end{equation}
with a weight $\alpha>0$. Since $1/P(\bar x)=a/\bar x+\alpha h$, it combines the EM preconditioner $\bar x/a$ of MLEM, which ignores the regularizer, with the inverse of the diagonal of the Hessian of the regularizer, and $\alpha$ accounts for the off-diagonal entries of that Hessian~\cite{ehrhardt2025magez}.

\paragraph*{Update} Both methods are preconditioned stochastic proximal-gradient methods,
\begin{equation}\label{eq:basestep}
x_{k+1}=\Pos{x_k-\eta_kP_k\odot\tilde g_k},\qquad k\ge0,
\end{equation}
with step sizes $\eta_k>0$, diagonal preconditioners $P_k$, equal to~\eqref{eq:magez} at the last iteration up to $k$ at which the preconditioner is recomputed (see below), and SVRG gradient approximations $\tilde g_k$ of $\nabla f(x_k)$ \cite{johnson2013}. An epoch consists of $n$ iterations, and at the snapshot iterations $k=0,2n,4n,\dots$, the first of every second epoch, the snapshot $v=x_k$ is taken and the gradients $\nabla f^{(i)}(v)$, $i=1,\dots,n$, and $\nabla f(v)$ are computed and stored. At the other iterations, a fixed seed is used for all problems and subset indices are drawn at random without replacement. Then
\begin{equation}\label{eq:svrg}
\tilde g_k=\begin{cases}\nabla f(x_k), \ k\in\{0,2n,4n,\dots\},\\ \nabla f^{(i_k)}(x_k)-\nabla f^{(i_k)}(v) +\nabla f(v),  \ \text{o/w}.\end{cases}
\end{equation}

\paragraph*{\mzone{}} On the NeuroLF data \mzone{} uses $n=32$ subsets, the OSEM image as $x_0$, and the preconditioner~\eqref{eq:magez} with $\bar x_{\mathrm s}$ in place of $\bar x$ and $\alpha=1.5$, recomputed at iterations $0$, $n$, $2n$, $4n$ and $6n$. The step size is $3$ in the first $11$ iterations, $2.2$ up to iteration $4n$ and $1$ from iteration $10n$. At the snapshots at iterations $4n$ and $6n$ it is replaced by the minimum of the previous step size and a Barzilai--Borwein step size \cite{barzilai1988}.

\paragraph*{\mztwo{}} On the NeuroLF data \mztwo{} uses $n=8$ subsets, so that an epoch is $8$ iterations and a snapshot is taken every $16$ iterations. The preconditioner~\eqref{eq:magez} has $\alpha=2$ and is recomputed at iterations $0$, $4$ and $n$ and then frozen. The step sizes vanish as $\eta_k=3.5/(1+0.01k)$. The initial image $x_0$ is the OSEM image smoothed by a Gaussian of $6$\,mm FWHM. No convergence result is known for \mzone{} or \mztwo{}, and none of our results need one.

\section{Proposed method}\label{sec:method}
\subsection{The learned update}\label{sec:design}

The learned method keeps the preconditioners $P_k$ with their recomputation schedule, the gradient estimates $\tilde g_k$, the snapshot schedule, the subsets and the initial image of \mztwo{} (Section~\ref{sec:baseline}), but uses the subsets in a fixed order (Section~\ref{sec:protocol}) and replaces its step~\eqref{eq:basestep} by
\begin{equation}\label{eq:update}
x_{k+1}=\Pos{x_k-M_k\theta_k},
\end{equation}
where $\theta_k$ are the parameters for iteration $k$, shared by all problems, and $M_k$ is a linear operator from the parameter space to $\X$, which may depend in any way on $x_k$, and hence on $\theta_0,\dots,\theta_{k-1}$, but not on $\theta_k$. Then $x_k-M_k\theta$ is affine in $\theta$, which makes the training loss convex (Section~\ref{sec:fy}) and allows fast, globally convergent algorithms for training.

We now specify the parametrization in~\eqref{eq:update}, which combines directions computed from these quantities. Algorithm~\ref{alg:test} states the learned method on a new scan.

At iteration $k$, we use four directions: a scaled gradient $v^{\mathrm G}_k$, an EM step $v^{\mathrm E}_k$, a further preconditioned step $v^{\mathrm P}_k$ and the momentum $v^{\mathrm M}_k$,
\begin{equation*}
\begin{aligned}
v^{\mathrm G}_k&=\lambda\,\tilde g_k, & v^{\mathrm E}_k&=(x_k/a)\odot\tilde g_k,\\
v^{\mathrm P}_k&=P_k\odot\tilde g_k, & v^{\mathrm M}_k&=x_k-x_{k-1},
\end{aligned}
\end{equation*}
with $x_{-1}=x_0$, and combine them as
\begin{equation}\label{eq:k3}
M_k\theta_k=\theta^{\mathrm G}_k\,v^{\mathrm G}_k+K_{\theta^{\mathrm E}_k}v^{\mathrm E}_k+K_{\theta^{\mathrm P}_k}v^{\mathrm P}_k-K_{\theta^{\mathrm M}_k}v^{\mathrm M}_k,
\end{equation}
with parameters $\theta_k=(\theta^{\mathrm G}_k,\theta^{\mathrm E}_k,\theta^{\mathrm P}_k,\theta^{\mathrm M}_k)\in[0,\infty)\times\R^6\times\R^6\times\R^6$. Here $\lambda=m/\bar a$, where $m$ and $\bar a$ are the means over the FOV of the initial image $x_0$ and of the sensitivity $a$. The factor $x_k/a$ in $v^{\mathrm E}_k$ is the EM preconditioner: for $\beta=0$ and the full gradient, $x_k-v^{\mathrm E}_k$ is the MLEM update~\cite{kaufman1987}. The prior-aware preconditioner $P_k$ is~\eqref{eq:magez} from~\cite{ehrhardt2025magez}. Each $K_\vartheta$, $\vartheta\in\R^6$, is a $3\times3\times3$ convolution with zero padding at the image boundary. Its weights $\vartheta(\delta_1,\delta_2,\delta_3)$, $\delta_i\in\{-1,0,1\}$, are invariant under the reflections $\delta_i\mapsto-\delta_i$ and under $\delta_1\leftrightarrow\delta_2$, which leaves six free weights. These are symmetries of a cylindrical scanner with its axis along $\delta_3$, so a kernel with them treats directions that the scanner treats alike in the same way. Training without these symmetries did not meaningfully improve performance. Imposing them keeps the number of parameters per iteration small, six instead of $27$ per kernel. The direction $M_k\theta_k$ is linear in $\theta_k$, so~\eqref{eq:k3} is of the form~\eqref{eq:update} and Sections~\ref{sec:stage}--\ref{sec:guarantees} apply to it. With $\theta^{\mathrm G}_k$, $\theta^{\mathrm E}_k$ and $\theta^{\mathrm M}_k$ zero, and $\theta^{\mathrm P}_k$ equal to $\eta_k$ at the center and zero elsewhere, the update is the \mztwo{} step~\eqref{eq:basestep}. We call the learned method \gkhb{}, for Greedy Kernel Heavy Ball. The scalar $\lambda$ is a scalar version of the EM preconditioner at the initial image, $x_0/a$, in which the image and the sensitivity are replaced by their means. It is constant over the iterations but differs between problems, and it lets one coefficient $\theta^{\mathrm G}_k$ suit problems with different count levels and sensitivities.

\begin{algorithm}[!t]
\caption{\gkhb{} on a new scan}\label{alg:test}
\begin{algorithmic}[1]
\Require function $f=\frac1n\sum_{i=1}^nf^{(i)}$; sensitivity image $a=A^\top\one$; initial image $x_0$ (Section~\ref{sec:baseline}); subset indices $i_k$ in the fixed order used in training (Section~\ref{sec:protocol}); learned coefficients $\theta_k=(\theta^{\mathrm G}_k,\theta^{\mathrm E}_k,\theta^{\mathrm P}_k,\theta^{\mathrm M}_k)$, $k=0,\dots,K-1$
\State $x_{-1}=x_0$; $\lambda=m/\bar a$, with $m$, $\bar a$ the means of $x_0$ and $a$ over the FOV
\For{$k=0,1,\dots,K-1$ until stopping criterion met}
  \If{$k\in\{0,4,n\}$} \State $P_k=P(x_k)$ \Comment{\eqref{eq:magez}, schedule of \mztwo{}} \Else \State $P_k=P_{k-1}$ \EndIf
  \If{$k\in\{0,2n,4n,\dots\}$} \State $v=x_k$; compute and store $\nabla f^{(i)}(v)$, $i=1,\dots,n$, and $\nabla f(v)$ \EndIf
  \State compute $\tilde g_k$ by~\eqref{eq:svrg} with the subset $i_k$
  \State $d_k=M_k\theta_k$ by~\eqref{eq:k3}
  \State $x_{k+1}=\pos{x_k-d_k}$
\EndFor
\State \Return $x_{k+1}$
\end{algorithmic}
\end{algorithm}

\subsection{Greedy training}\label{sec:stage}

Training (Algorithm~\ref{alg:train}) applies the learned method to $N$ training problems simultaneously, with iterates $x_{j,k}$ and operators $M_{j,k}$, $j=1,\dots,N$. At iteration $k$ the parameters $\theta_0,\dots,\theta_{k-1}$ have already been learned, so $x_{j,k}$ and $M_{j,k}$ are known for every problem. The parameters $\theta_k$ are then computed by minimizing a training loss over all $N$ problems (Section~\ref{sec:fy}), and every problem is advanced by~\eqref{eq:update}, $x_{j,k+1}=\pos{x_{j,k}-M_{j,k}\theta_k}$.
\paragraph*{Approximate minimizers and training error} Our training loss uses the distance of the iterates to the minimizers $\xs_j$ of the training problems rather than using the objective value, since evaluating $f_j$ at every trial parameter would cost a pass through the data of each problem. The minimizers are not available in closed form, so at iteration $k$ we use an approximate minimizer $\xh_{j,k}$ in place of $\xs_j$, computed by running an iterative algorithm on problem $j$. In our experiments this is done once for each problem, before training, and the result is used at every iteration, $\xh_{j,k}=\xh_j$. The training iterates then converge to a neighborhood of $\xs_j$ (Theorem~\ref{thm:rate}(a)). For convergence to $\xs_j$ itself, the approximate minimizers can be refined, that is, replaced by more accurate ones during training: at some iterations $k$ of the learned method, the iterative algorithm is continued from $\xh_{j,k-1}$, for any number of its own iterations, to obtain $\xh_{j,k}$, and at all others $\xh_{j,k}=\xh_{j,k-1}$. The index $k$ thus always counts the iterations of the learned method, not those of the algorithm that computes the approximate minimizers. With a weight $\omega_j=1/(d\,m_j^2)$, where $m_j$ is the mean of the initial image over the FOV, we define the training error at iteration $k$ by
\begin{equation}\label{eq:ek}
E_k=\frac1{2N}\sum_{j=1}^N\omega_j\norm{x_{j,k}-\xh_{j,k}}^2 .
\end{equation}
The natural choice of $\theta_k$ minimizes the training error of the next iterate, which is nonconvex in $\theta$ due to the clipping. Simply removing the clipping from the loss gives the quadratic loss shown in Section~\ref{sec:fy}, to which the linear rate of Theorem~\ref{thm:rate} does not extend (Appendix~\ref{app:rate}). We therefore use the Fenchel--Young loss, which is convex.

\subsection{The Fenchel--Young loss}\label{sec:fy}
This section and the next apply to any parametrized update rule whose step, before the projection, is linear in its parameters. We state the construction for the projection $\proj$ onto a general nonempty closed convex set $\C\subset\X$, with indicator $\iota_{\C}$ and normal cone $\NC$. For the nonnegative orthant, $\proj=\pos{\cdot}$. For an unprojected $z\in\X$ and an approximate minimizer $\xh\in\C$, the projected loss is $\mP(z;\xh)=\frac12\norm{\proj z-\xh}^2$. The quadratic loss $\mQ(z;\xh)=\frac12\norm{z-\xh}^2$ ignores the projection, and is a convex upper bound that is exact on $\C$. We use the tighter Fenchel--Young loss \cite{blondel2019proj,blondel2020fy,wangbenning2023}, generated by $\Phi=\frac12\norm\cdot^2+\iota_{\C}$ with convex conjugate $\Phi^*$,
\begin{equation}\label{eq:losses}
\begin{aligned}
\mFY(z;\xh)&=\Phi^*(z)+\Phi(\xh)-\ip{z}{\xh}\\
&=\tfrac12\norm{z-\xh}^2-\tfrac12\dist^2(z,\C).
\end{aligned}
\end{equation}
For the nonnegative orthant, $\dist(z,\C)=\norm{\pos{-z}}$ and
\begin{equation}\label{eq:lossorth}
\mFY(z;\xh)=\tfrac12\norm{\pos z-\xh}^2+\ip{\xh}{\pos{-z}},
\end{equation}
that is, the projected loss plus a linear penalty on the negative part of $z$ wherever $\xh$ is positive. More generally, $\Phi=\frac12\norm\cdot^2+g$ with a proper, closed, convex function $g$ generates a Fenchel--Young loss, but we prove the guarantees of Section~\ref{sec:guarantees} for projections only: their proof (Appendix~\ref{app:rate}) uses the optimality condition $-\nabla f_j(\xs_j)\in\NC(\xs_j)$ of the constrained problem, and does not carry over directly to other functions $g$.

\begin{lemma}[The Fenchel--Young loss \cite{blondel2019proj, blondel2020fy}]\label{lem:fy}
Let $\xh\in\C$. Then the following hold.
\begin{enumerate}
\item[(a)] $\mP(z;\xh)\le\mFY(z;\xh)\le\mQ(z;\xh)$ for every $z\in\X$, with equality throughout if $z\in\C$.
\item[(b)] $\mFY(\cdot;\xh)$ is convex and continuously differentiable, with $\nabla_z\mFY(z;\xh)=\proj z-\xh$.
\end{enumerate}
\end{lemma}

\begin{figure}[!t]
\centering
\begin{tikzpicture}
\begin{groupplot}[
  group style={group size=2 by 1, horizontal sep=8mm, ylabels at=edge left},
  width=0.53\columnwidth, height=0.34\columnwidth,
  xmin=-1.5, xmax=2.5, ymin=0, ymax=2.5, enlarge y limits={upper,value=0.02},
  xtick={-1,0,1,2}, ytick={0,1,2},
  tick label style={font=\scriptsize}, label style={font=\footnotesize},
  title style={font=\footnotesize, yshift=-2mm},
  xlabel={$z_p$}, ylabel={loss},
  axis line style={black!80, line width=0.4pt}, tick style={black!80},
  tick align=outside, axis lines*=left,
  samples=241, domain=-1.5:2.5, every axis plot/.append style={line join=round}]
\nextgroupplot[title={$\xh_p=1$},
  legend to name=leglosses, legend columns=3,
  legend style={draw=none, font=\footnotesize, /tikz/every even column/.append style={column sep=1mm}},
  legend cell align=left]
\addplot[draw=none, fill=black!6, forget plot] coordinates {(-1.5,0) (0,0) (0,2.55) (-1.5,2.55)} \closedcycle;
\addplot[black, line width=0.7pt, dashed] {0.5*(x-1)^2};
\addplot[cA, line width=1.2pt] {0.5*(x-1)^2-0.5*(min(x,0))^2};
\addplot[black!60, line width=0.9pt, dotted] {0.5*(max(x,0)-1)^2};
\legend{quadratic $\mQ$, Fenchel--Young $\mFY$, projected $\mP$}
\nextgroupplot[title={$\xh_p=0$}]
\addplot[draw=none, fill=black!6, forget plot] coordinates {(-1.5,0) (0,0) (0,2.55) (-1.5,2.55)} \closedcycle;
\addplot[black, line width=0.7pt, dashed] {0.5*x^2};
\addplot[cA, line width=1.2pt] {0.5*x^2-0.5*(min(x,0))^2};
\addplot[black!60, line width=0.9pt, dotted] {0.5*(max(x,0))^2};
\end{groupplot}
\node[anchor=north] at ($(group c1r1.south)!0.5!(group c2r1.south)+(0,-8mm)$) {\pgfplotslegendfromname{leglosses}};
\end{tikzpicture}
\caption{The three losses for a single voxel, $z_p\in\R$, with approximate minimizer $\xh_p=1$ (left) and $\xh_p=0$ (right). Candidates in the shaded region are clipped to zero. All agree for $z_p\ge0$. For $z_p<0$ and $\xh_p=0$, the Fenchel--Young loss equals the projected loss, whereas the quadratic loss also penalizes the negative values that the clipping removes.}
\label{fig:losses}
\end{figure}
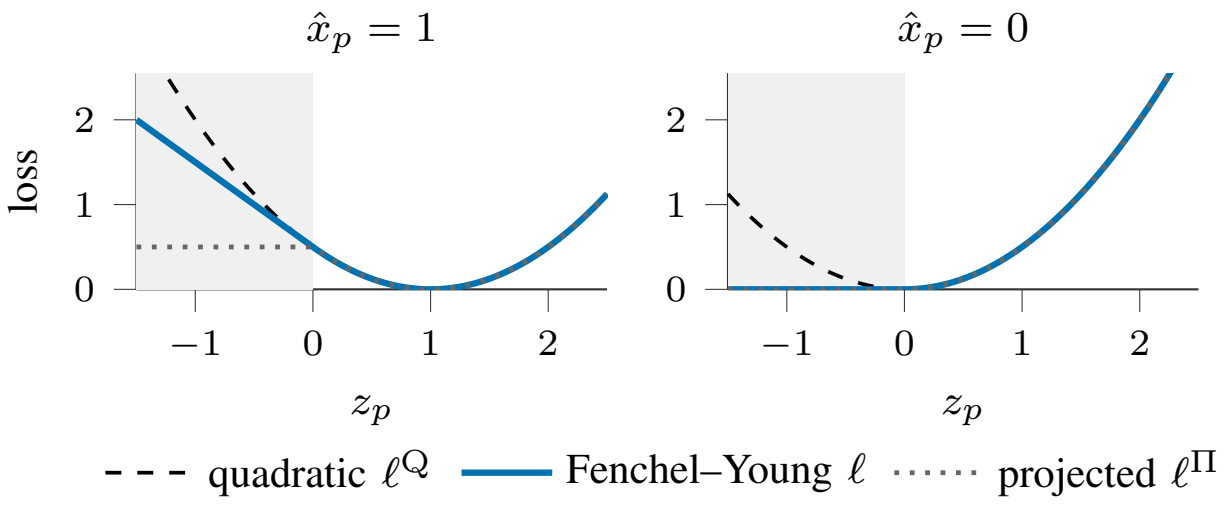
\paragraph*{The training loss} At iteration $k$ we learn parameters by minimizing the training loss
\begin{equation}\label{eq:stageloss}
\Ls_k(\theta)=\frac1N\sum_{j=1}^N\omega_j\mFY\bigl(x_{j,k}-M_{j,k}\theta;\ \xh_{j,k}\bigr).
\end{equation}
Without the constraint, $\C=\X$, the three losses of Lemma~\ref{lem:fy} coincide, and $\Ls_k$ is the least-squares training loss of greedy learning for smooth problems \cite{fahy2024greedy}.

By Lemma~\ref{lem:fy}(b), $\Ls_k$ is convex and continuously differentiable, but in general not twice differentiable. Its gradient $\nabla\Ls_k(\theta)=-\frac1N\sum_j\omega_jM_{j,k}^\top\bigl(\pos{x_{j,k}-M_{j,k}\theta}-\xh_{j,k}\bigr)$ is piecewise affine and Lipschitz continuous, so gradient descent with a fixed step size would converge. As $\theta$ has only a few entries, we instead minimize $\Ls_k$ by a semismooth Newton method with backtracking \cite{qi1993,ulbrich2011}. We initialize the parameters at either zero, or at the best step along the scaled gradient estimate if its loss is lower (Section~\ref{sec:guarantees}). Algorithm~\ref{alg:train} summarizes training.

\begin{algorithm}[!t]
\caption{Greedy training}\label{alg:train}
\begin{algorithmic}[1]
\Require training problems $F_j$ with initial images $x_{j,0}$ and approximate minimizers $\xh_{j,k}$ (Section~\ref{sec:protocol}), $j=1,\dots,N$; subset indices $i_k$ in a fixed order, the same for all problems; a stopping criterion, e.g.\ a tolerance on the training error~\eqref{eq:ek}
\For{$k=0,1,2,\dots$ until the stopping criterion is met}
  \State for every problem, compute $P_k$ by~\eqref{eq:magez} and $\tilde g_k$ by~\eqref{eq:svrg} with the subset $i_k$, and form $M_{j,k}$, e.g.\ by~\eqref{eq:k3}
  \State $\theta_k \approx \arg\min_\theta \Ls_k(\theta)$ \Comment{\eqref{eq:stageloss}}
  \State $x_{j,k+1}=\pos{x_{j,k}-M_{j,k}\theta_k}$, $j=1,\dots,N$
\EndFor
\State \Return $\theta_0,\dots,\theta_{K-1}$
\end{algorithmic}
\end{algorithm}
\subsection{Guarantees}\label{sec:guarantees}
We first show that training never increases the training error $E_k$ defined in~\eqref{eq:ek} (Theorem~\ref{thm:descent}), and then that, if the learned steps are no worse than gradient steps at the iterations where the full gradient is computed, it decreases at a linear rate (Theorem~\ref{thm:rate}).

\begin{assumption}\label{ass:setup}
At every iteration the parameters satisfy $\Ls_k(\theta_k)\le\Ls_k(0)$, that is, the learned step is no worse than $\theta=0$, which leaves the iterates unchanged.
\end{assumption}

\begin{theorem}[Descent of the training error]\label{thm:descent}
Let Assumption~\ref{ass:setup} hold. Then
\begin{equation}\label{eq:descent}
\frac1{2N}\sum_{j=1}^N\omega_j\norm{x_{j,k+1}-\xh_{j,k}}^2\le \Ls_k(\theta_k)\le E_k .
\end{equation}
In particular, $E_{k+1}\le E_k$ if $\xh_{j,k+1}=\xh_{j,k}$ for all $j$, and $(E_k)$ is non-increasing if the approximate minimizers are fixed.
\end{theorem}
\begin{proof}
By Lemma~\ref{lem:fy}(a), $\frac12\norm{x_{j,k+1}-\xh_{j,k}}^2\le\mFY(x_{j,k}-M_{j,k}\theta_k;\xh_{j,k})$; multiplying by $\omega_j$ and averaging gives the first inequality. The second is Assumption~\ref{ass:setup}, since $\Ls_k(0)=E_k$. If $\xh_{j,k+1}=\xh_{j,k}$ for all $j$, the left-hand side of~\eqref{eq:descent} is $E_{k+1}$.
\end{proof}
Theorem~\ref{thm:descent} holds at every iteration, including those with subset gradients, so the stochastic steps never increase the training error. Theorem~\ref{thm:rate} below uses this to carry the decrease achieved at the gradient iterations through the iterations in between. Theorem~\ref{thm:descent} also assumes nothing about $f_j$, the baseline or the parametrization. Our Newton method satisfies Assumption~\ref{ass:setup} by construction, since its starting point has a loss of at most $\Ls_k(0)$ and its line search only decreases $\Ls_k$. The theorem does not say how fast the training error decreases. For this, we compare the learned steps with gradient steps.

We call $k$ a gradient iteration if the full gradients $\nabla f_j(x_{j,k})$ are computed there; for the learned method, these are the snapshot iterations $k=0,2n,4n,\dots$ (Section~\ref{sec:baseline}). The gradient of problem $j$ is scaled by a constant $\lambda_j>0$, for \gkhb{} the scalar $\lambda$ of Section~\ref{sec:design}.

\begin{definition}\label{def:linear}
A sequence $(a_k)$ converges linearly to $a$ if there exist $C\ge0$ and $q\in[0,1)$ such that $\norm{a_k-a}\le C\,q^k$ for all $k$, and it converges linearly to a neighborhood of $a$ of radius $r\ge0$ if instead $\norm{a_k-a}\le C\,q^k+r$ for all $k$.
\end{definition}

\begin{assumption}\label{ass:curv}
\begin{enumerate}
\item[(i)] Each $f_j$ is convex on $\C$ and twice continuously differentiable on a neighborhood of $\C$, with a minimizer $\xs_j$ of $F_j$.
\item[(ii)] There exist $0<\mu\le L$ such that $\mu\Id\preceq\lambda_j\nabla^2f_j(x)\preceq L\Id$ for all $j$ and all $x$ in a convex set $U_j\subset\C$ that contains $\xs_j$ and all training iterates $x_{j,k}$.
\end{enumerate}
\end{assumption}
\begin{assumption}\label{ass:gradfit}
The gradient iterations are $k_s=ms$, $s=0,1,2,\dots$, for some integer $m\ge1$, and at each of them the learned step is no worse than the best gradient step,
\begin{equation}\label{eq:gradfit}
\begin{gathered}
\Ls_k(\theta_k)\le\min_{\tau\ge0}\Ls^{\mathrm g}_k(\tau), \text{ where }\\ \Ls^{\mathrm g}_k(\tau)=\frac1N\sum_{j=1}^N\omega_j\,\mFY\bigl(x_{j,k}-\tau\lambda_j\nabla f_j(x_{j,k});\ \xh_{j,k}\bigr).
\end{gathered}
\end{equation}
\end{assumption}

\begin{theorem}[Training convergence with approximate minimizers]\label{thm:rate}
Let Assumptions~\ref{ass:setup}, \ref{ass:curv} and~\ref{ass:gradfit} hold, and let the approximate minimizers change only at gradient iterations. Then the following hold.
\begin{enumerate}
\item[(a)] (Fixed approximate minimizers.) If $\xh_{j,k}=\xh_j$ for all $k$, then each $x_{j,k}$ converges linearly to a neighborhood of $\xs_j$ whose radius is zero if $\xh_j = \xs_j$ for all $j$.
\item[(b)] (Convergence.) If $\xh_{j,k}\to\xs_j$ for every $j$, then $x_{j,k}\to\xs_j$ for every $j$.
\item[(c)] (Linear convergence.) If $\xh_{j,k}\to\xs_j$ linearly for every $j$, then $x_{j,k}\to\xs_j$ linearly for every $j$.
\end{enumerate}
\end{theorem}
The proof is in Appendix~\ref{app:rate}. Condition~\eqref{eq:gradfit} compares the learned step with a gradient step. It constrains only the gradient iterations, one in every $m$ ($m=2n$ for \gkhb{}), and it holds by construction if the update contains a gradient step and the method that minimizes $\Ls_k$ starts at the best step along it, as for \gkhb{} (see the end of this section). Stochasticity enters only between gradient iterations, where Theorem~\ref{thm:descent}, which needs only Assumption~\ref{ass:setup}, ensures that the training error does not increase. The rate comes from the gradient iterations alone.

The theorem considers the training problems only and also holds for the projected loss, but only the Fenchel--Young loss makes the problem of every iteration convex.

\begin{corollary}[Assumption~\ref{ass:curv} for the PET problems]\label{cor:pet}
Suppose that every training problem $j=1,\dots,N$, with forward operator $A_j$ and measured counts $y_j$, satisfies $\kappa_j>0$ on the FOV and $A_j^\top y_j\ne0$. If Assumption~\ref{ass:setup} holds and, for each $j$, the approximate minimizers $(\xh_{j,k})_{k\ge0}$ are fixed or converge linearly to the minimizer of $F_j$, as in Theorem~\ref{thm:rate}(a) or~(c), then Assumption~\ref{ass:curv} holds.
\end{corollary}
The proof is in Appendix~\ref{app:cor}. The Hessian $\nabla^2 f_j$ is positive definite on $\C$, although neither $D_j$~\cite[Sec.~18.2.3]{fesslerbook} nor $S_j$ is strictly convex on its own, and the boundedness of the iterates (via Theorem~\ref{thm:descent}) restricts it to a compact subset $U_j\subset\C$, where its eigenvalues are bounded above and away from zero.

Theorem~\ref{thm:rate} applies to the training of \gkhb{}, and Corollary~\ref{cor:pet} gives Assumption~\ref{ass:curv}. We minimize the function $\Ls^{\mathrm g}_k$ over $\tau\ge0$ to find $\tau^\star_k$, and the Newton method starts at $\theta=(\tau^\star_k,0,0,0)$ or at zero, whichever has the lower loss, and its line search only decreases $\Ls_k$, so~\eqref{eq:gradfit} holds by construction.

\section{Experiments}\label{sec:exp}
All experiments use the Positrigo NeuroLF brain scanner. Section~\ref{sec:protocol} describes the set-up, and Section~\ref{sec:speed} compares the learned methods with BSREM~\cite{depierro2001,ahn2003}, SVRG (EM)~\cite{twyman2023}, \mzone{}~\cite{ehrhardt2025magez,magezcode} and \mztwo{}~\cite{speedycode}.

\begin{figure}[t]
\centering
\includegraphics[width=\columnwidth]{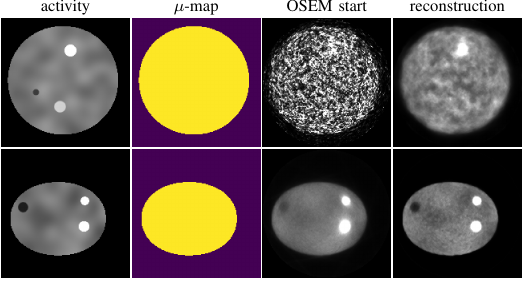}
\caption{Two of the $24$ generated training problems: one transverse slice of the true activity, the attenuation map ($\mu$-map), the OSEM start image, and the reconstruction, which is the approximate minimizer $\xh$ used as the training target. In each row, the activity, the OSEM start image and the reconstruction share a gray scale from zero to twice the mean activity in the object, and larger values are clipped. Top: $4.3\times10^5$ trues, or $0.55$ per object voxel, a scatter fraction of $0.47$ and a randoms fraction of $0.23$. Bottom: $2.3\times10^8$ trues, or $315$ per object voxel, and fractions $0.49$ and $0.39$.}
\label{fig:generator}
\end{figure}

\begin{figure*}[t]
\centering
\includegraphics[width=\textwidth]{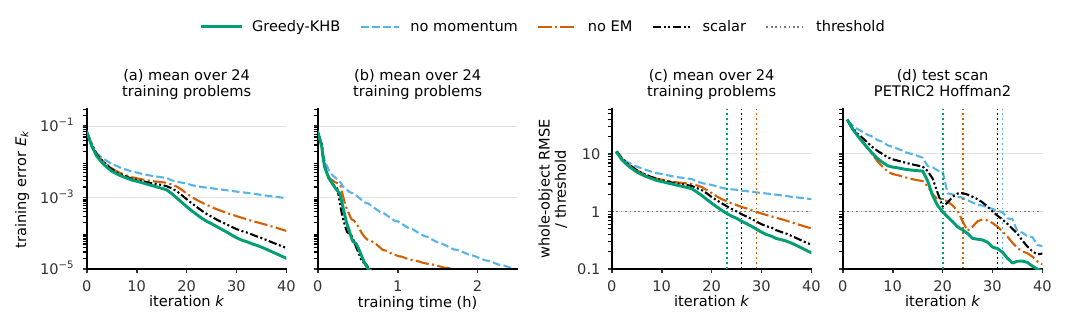}
\caption{Training error and whole-object error of \gkhb{} and its three ablations over the first $40$ of the $126$ to $240$ iterations they were trained for (Section~\ref{sec:protocol}), and in (b) until the training error falls below $10^{-5}$. (a) The training error~\eqref{eq:ek} on the training problems. (b) The same against the training time, not counting the computation of the approximate minimizers; the first $40$ iterations take about half an hour. (c) The whole-object root-mean-square error divided by its threshold, as in Fig.~\ref{fig:test}, averaged over the training problems. (d) The same on the PETRIC2 Hoffman2 test scan, a scan of middle difficulty: \gkhb{} meets all thresholds on it after $25$\,s, against $13$ to $37$\,s on the six test scans (Table~\ref{tab:results}). A dotted vertical line in the color of each method marks the first iteration from which the error stays below its threshold for $10$ consecutive iterations.}
\label{fig:training}
\end{figure*}

\begin{table*}[t]\centering\footnotesize\setlength{\tabcolsep}{3.5pt}
\caption{Seconds until the PETRIC thresholds are met on the six test scans, with the epochs in brackets. The fastest method on each scan is in bold. ---: not met within the run.}
\label{tab:results}
\begin{tabular}{@{}llcccccccc@{}}\toprule
& & \multicolumn{4}{c}{Handcrafted} & \multicolumn{4}{c}{Greedy learned}\\\cmidrule(lr){3-6}\cmidrule(l){7-10}
& & BSREM~\cite{ahn2003} & SVRG (EM)~\cite{twyman2023} & \mzone{}~\cite{magezcode} & \mztwo{}~\cite{speedycode} & \textbf{\gkhb{}} (proposed) & no momentum & no EM & scalar\\\midrule
PETRIC2 & Esser2 & --- & $76$ $(11.6)$ & $41$ $(2.5)$ & $83$ $(12.3)$ & $\mathbf{24}$ $(2.6)$ & $36$ $(4.4)$ & $36$ $(4.4)$ & $35$ $(4.1)$\\
 & Hoffman2 & --- & $128$ $(13.6)$ & $43$ $(2.7)$ & $71$ $(10.3)$ & $\mathbf{25}$ $(2.8)$ & $36$ $(4.4)$ & $30$ $(3.9)$ & $36$ $(4.3)$\\
PETRIC2 & Esser & --- & $61$ $(9.6)$ & $39$ $(2.5)$ & $74$ $(11.5)$ & $\mathbf{22}$ $(2.4)$ & $27$ $(3.6)$ & $25$ $(3.1)$ & $29$ $(3.8)$\\
 & Hoffman & --- & $33$ $(3.4)$ & $35$ $(2.1)$ & $23$ $(3.4)$ & $\mathbf{13}$ $(1.5)$ & $21$ $(2.4)$ & $\mathbf{13}$ $(1.6)$ & $14$ $(1.8)$\\
PETRIC1 & Esser & --- & --- & $47$ $(3.3)$ & $56$ $(8.4)$ & $\mathbf{25}$ $(2.9)$ & $35$ $(4.4)$ & $\mathbf{25}$ $(3.1)$ & $\mathbf{25}$ $(3.0)$\\
 & Hoffman & --- & --- & $67$ $(4.5)$ & $109$ $(17.0)$ & $\mathbf{37}$ $(4.4)$ & --- & --- & ---\\\bottomrule
\end{tabular}
\end{table*}

\begin{figure*}[t]
\centering
\includegraphics[width=\textwidth]{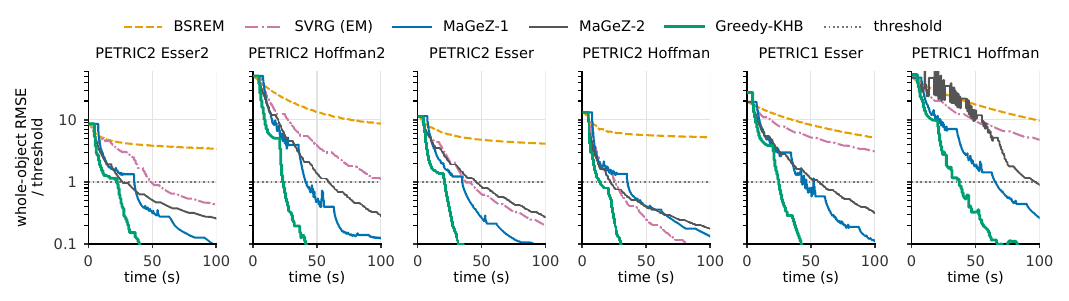}
\caption{\gkhb{} is the first of these methods to bring the whole-object error below its threshold on all six test scans. The plots show the root-mean-square difference between the image and the reference minimizer $\xref$ over the whole object, divided by its threshold, $1\%$ of the mean of $\xref$ over the background, which is met below the dotted line. All methods start from the smoothed OSEM image, except the handcrafted methods on the PETRIC1 scans, which start from the OSEM image itself.}
\label{fig:test}
\end{figure*}

\begin{figure}[t]
\centering
\includegraphics[width=\columnwidth]{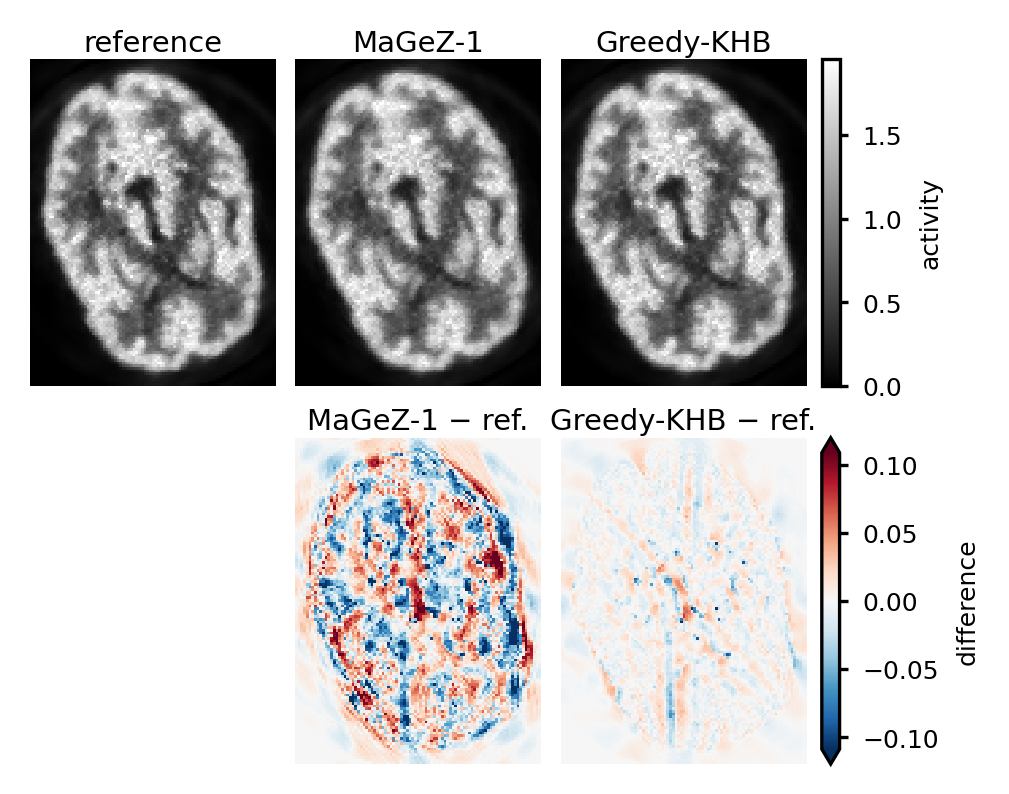}
\caption{Reconstructions of the PETRIC1 Hoffman test scan at $25$\,s. Top: one transverse slice of the reference reconstruction $\xref$, of \mzone{} and of \gkhb{}. Bottom: the differences of \mzone{} and of \gkhb{} to $\xref$, shown on $\pm20\%$ of the background mean of $\xref$.}
\label{fig:recons}
\end{figure}

\subsection{Set-up}\label{sec:protocol}

\paragraph*{Training and test data} Each of the $24$ training problems combines a model of the scanner with a random object, which has an elliptical outline, a smooth background and hot and cold spheres, and with random counts, scatter and randoms (Figure~\ref{fig:generator}). Their counts per object voxel, that is, the expected counts divided by the number of voxels in the object, range from $0.55$ to $640$. The training problems have $161\times161\times95$ voxels of $(1.66\,\mathrm{mm})^3$. No PETRIC data enters training. The six test scans are all of the Esser and Hoffman phantoms. The PETRIC1 acquisitions of Esser and Hoffman have PETRIC1's default $\beta=1/700$, and $83$ and $800$ counts per object voxel. The PETRIC2 evaluation data Esser2 and Hoffman2 have $\beta=1.5/7000$ and $2/7000$, and $1.2$ and $6.4$ counts per object voxel. The Esser and Hoffman scans of the PETRIC2 data are Poisson resamplings of the PETRIC1 acquisitions with $1\%$ of their counts, and have the same $\beta$ as Esser2 and Hoffman2, and $0.83$ and $8.0$ counts per object voxel. Esser2 and Hoffman2 have $163\times163\times95$ voxels, and the other four scans have the same shape as the training problems. In all problems, for training and for testing, the regularizer~\eqref{eq:rdp} has $\gamma=2$, the neighborhoods $\mathcal N_p$ of the $26$ nearest neighbors, and weights $w_{pq}$ that decrease with the distance between voxels $p$ and $q$, as in the PETRIC challenges. In every training problem, $r>0$ in every bin and $\kappa>0$ on the FOV, so the assumption of Section~\ref{sec:problem} and the conditions of Corollary~\ref{cor:pet} on the problems hold.

\paragraph*{Approximate minimizers} The reference minimizers for training are computed by \mztwo{} with a fixed subset order for $14$ epochs, followed by a projected Newton--CG method~\cite{bertsekas1982}, for at most $20$ iterations or until the root-mean-square value over the FOV of the residual $x-\pos{x-(m/\bar a)\nabla f(x)}$ is below $10^{-7}m$, where $m$ and $\bar a$ are the means over the FOV of the initial image and of the sensitivity (Section~\ref{sec:design}).

\paragraph*{Evaluation} As in the PETRIC challenges~\cite{dacosta2026}, an image meets the thresholds when its root-mean-square errors over the whole object and over the background are below $1\%$, and its error in the mean over every volume of interest is below $0.5\%$, of the background mean of the reference minimizer $\xref$ of the scan. We report the time and the epochs at the first of $10$ consecutive iterations that meet the thresholds. All methods use the parallelproj projector~\cite{parallelproj} through SIRF~\cite{sirf} and STIR~\cite{stir}, and all times are measured on one desktop computer with an NVIDIA GeForce RTX 3060 GPU.

\paragraph*{Baselines} We compare with four handcrafted methods. BSREM~\cite{depierro2001,ahn2003} is run with the settings of the PETRIC2 example submission: the subsets in cyclic order, the step $0.3/(1+0.01e)$ in epoch $e$, and the preconditioner $n(x+10^{-3}\max x_0)/(a+10^{-4}\max a)$. Its numbers of subsets are those set for the PETRIC2 data, $n=8$ for the Esser scans and $n=16$ for the Hoffman scans. SVRG with the modified EM preconditioner of Twyman et al.~\cite{twyman2023}, which we call SVRG (EM), uses the same subsets and their settings for patient data, with the preconditioner $(x+10^{-6})/a$, recomputed during the first $5$ epochs and then frozen, the step $1/(1+0.1k/n)$, and a snapshot every second epoch. \mzone{} and \mztwo{} are described in Section~\ref{sec:baseline}. All methods start at the OSEM image smoothed by a Gaussian of $6$\,mm FWHM, except the handcrafted methods on the PETRIC1 scans, which start at the OSEM image itself. Tuning the step sizes, $\alpha$, the smoothing and the refresh schedule of \mztwo{} by random search on training problems, at $n=8$ and $n=16$, did not improve on its published settings.

\paragraph*{Learned methods} We report \gkhb{} (Section~\ref{sec:design}) and three ablations of it, which drop the momentum term of~\eqref{eq:k3} (no momentum), drop the EM term but keep the momentum (no EM), or replace the $3\times3\times3$ convolutions by scalar steps (scalar). All use the gradient term and are linear in their parameters, so Sections~\ref{sec:stage}--\ref{sec:guarantees} apply to them. They use the $n=8$ subsets of \mztwo{} and are trained on the same $24$ problems, \gkhb{} until the training error satisfies $E_k<5\times10^{-9}$, that is, until the root-mean-square error is below $10^{-4}$, and its ablations until $E_k<5\times10^{-7}$, in both cases for at most $240$ iterations ($30$ epochs). \gkhb{} reaches its tolerance after $K=235$ iterations ($29.4$ epochs) and scalar after $K=126$, whereas no momentum and no EM stop at $K=240$, with $E_K=5.8\times10^{-6}$ and $3.5\times10^{-6}$. Training took $3.3$\,h for \gkhb{} and $1.4$ to $2.9$\,h for the ablations on the computer described above, not counting the computation of the approximate minimizers. Figure~\ref{fig:training} shows the training error of the four methods over the first $40$ iterations and against the training time, together with their whole-object error on the training problems and on one test scan. The learned methods use the subsets in one fixed order, the same for all problems, in training and at test time. SVRG (EM), \mzone{} and \mztwo{} draw the subsets at random, but from a generator with a fixed seed, so they use the same sequence of subsets on every problem with the same $n$.

\subsection{Performance of \texorpdfstring{\gkhb{}}{Greedy-KHB}}\label{sec:speed}
Table~\ref{tab:results} gives the time and epochs to the thresholds on the six test scans, and Figure~\ref{fig:test} shows the whole-object error against time. \gkhb{} meets the thresholds first on every scan except the Hoffman scan of the PETRIC2 data, where its no-EM ablation is $0.1$\,s faster. On the PETRIC2 test scans Esser2 and Hoffman2 it needs $24$ and $25$\,s ($2.6$ and $2.8$ epochs), against $83$ and $71$\,s ($12.3$ and $10.3$ epochs) for \mztwo{} and $41$ and $43$\,s ($2.5$ and $2.7$ epochs) for \mzone{}. On the six test scans it needs $1.8$ to $3.5$ times less time than \mztwo{}, with $2.3$ to $4.8$ times fewer epochs. The gain in time is smaller than in epochs because an epoch of \gkhb{} takes about $20\%$ longer, and because the snapshot at the start weighs more in a shorter run. \mzone{} needs fewer epochs than \mztwo{} on all six scans, because its $n=32$ subsets give four times as many iterations per epoch, and about as many as \gkhb{} on all scans except the Hoffman scan of the PETRIC2 data. Its epochs take $2.1$ times as long as those of \mztwo{}, however, so \gkhb{} needs $1.7$ to $2.7$ times less time than \mzone{}, and $1.7$ to $1.9$ times less than the fastest handcrafted method on each scan. On the PETRIC1 Hoffman scan, \gkhb{} meets the thresholds after $37$\,s ($4.4$ epochs), against $67$\,s ($4.5$ epochs) for \mzone{} and $109$\,s ($17.0$ epochs) for \mztwo{}. It also lowers the ratio of the whole-object error to its threshold on this scan to $0.01$, after $180$\,s ($23.3$ epochs), when that of \mzone{} is $0.08$. Figure~\ref{fig:recons} shows the reconstructions on this scan at $25$\,s.

The other two handcrafted methods are slower. BSREM does not meet the thresholds on any test scan within the run. SVRG (EM) meets the thresholds on the four PETRIC2 scans, in $33$ to $128$\,s ($3.4$ to $13.6$ epochs), so \gkhb{} needs $2.5$ to $5.2$ times less time there. On the two PETRIC1 scans the whole-object error of SVRG (EM) is still decreasing at the end of the run, at $1.9$ and $1.7$ times its threshold. The regularization is five to seven times stronger on the PETRIC1 scans, with $\beta=1/700$, than on the PETRIC2 scans, and the preconditioner of SVRG (EM), unlike~\eqref{eq:magez}, ignores it, which may explain why SVRG (EM) does not meet the thresholds there. \gkhb{}, whose update contains both the EM and the prior-aware directions, meets the thresholds at both strengths.

The ablations in Table~\ref{tab:results} show what each part of the update contributes. No momentum needs $0.9$ to $1.8$ more epochs than \gkhb{} on the five scans on which it meets the thresholds. No EM needs $0.1$ to $1.8$ more epochs, the fewest on the Hoffman scan of the PETRIC2 data and the most on Esser2, and scalar needs $0.1$ to $1.5$ more. None of the three ablations meets the thresholds on the PETRIC1 Hoffman scan. On the training problems (Figure~\ref{fig:training}(c)), the mean whole-object error falls below its threshold after $23$ iterations for \gkhb{}, $26$ for scalar, $29$ for no EM and $64$ for no momentum, and the error of \gkhb{} is below its threshold on every training problem after $39$ iterations. In time, no EM is $0.1$\,s faster than \gkhb{} on the Hoffman scan of the PETRIC2 data, although it needs $0.1$ more epochs, because its iterations are cheaper.

\section{Discussion}\label{sec:discussion}
\paragraph*{Where the gain comes from} \gkhb{} keeps the $n=8$ subsets of \mztwo{} but needs $2.3$ to $4.8$ times fewer epochs, and on five of the six scans about as many as \mzone{}, whose $32$ subsets make its epochs $2.1$ times as long (Section~\ref{sec:speed}). The learned update thus makes about the progress per epoch of $32$ subsets at about the cost per epoch of $8$. Each of its parts contributes: each ablation needs more epochs on every scan on which it meets the thresholds, the one without momentum $0.9$ to $1.8$ more, and none of them meets the thresholds on the PETRIC1 Hoffman scan. While the theory guarantees convergence on the training problems, it does not explain why the learned method is faster than \mztwo{}: the rate in Theorem~\ref{thm:rate} comes from comparing the learned step with a gradient step at the gradient iterations.

\paragraph*{Generalization} No PETRIC data enters training, yet \gkhb{} meets the thresholds on all six phantom scans, at regularization strengths that differ by a factor of five to seven and, for Esser2 and Hoffman2, on an image grid other than that of the training problems. There are no convergence guarantees on new problems, however. Safeguarding~\cite{heaton2023}, which falls back to a convergent method when a check on the iterates fails, could provide them. The learned parameters depend only on the iteration index and are shared by all problems, so the method adapts to a problem only through its directions, the preconditioned gradients and the momentum, which are computed from the current iterate. Since $M_k$ in~\eqref{eq:update} may depend on $x_k$ in any way, further such directions can be added without losing the convexity of the training problems.

\paragraph*{Our PETRIC2 entry} Our own entry to PETRIC2~\cite{patriccode} applied a learned $5\times5\times5$ convolution to the preconditioned gradient of a tuned version of \mzone{} at each iteration of the first epoch, and then continued with that method with hand-picked step sizes, as beyond the first epoch the convolutions learned from subset gradients were close to zero. The convolutions were fitted by linear least squares on five of the PETRIC2 data sets, from several scanners, and were shared by all scanners. \gkhb{} differs from it: it is trained for one scanner, on simulated problems only, it learns every iteration with a convex loss that accounts for the nonnegativity constraint, it combines four directions, and it comes with convergence guarantees on the training problems.

\paragraph*{Scope} The experiments use six phantom scans of one scanner, so they do not show how the method performs on patient data or on other scanners. The handcrafted methods use their published or PETRIC default settings, except for the initial image. The guarantees need an objective that is twice continuously differentiable on a neighborhood of $\C$, as the smoothed RDP is, so they do not cover nonsmooth priors such as total variation.

\section{Conclusion}\label{sec:conclusion}
We have extended greedy learning to methods that use subset gradients and to convex constraints, and applied it to PET reconstruction. The Fenchel--Young loss, a convex function that is exact on nonnegative images, makes the training loss of every iteration convex. If the learned steps are no worse than gradient steps at the snapshot iterations, which holds by our construction, the training iterates converge linearly, up to the accuracy of the approximate minimizers. With an update that contains the step of \mztwo{}, the winner of PETRIC2, learned kernels trained only on generated problems reach the PETRIC thresholds on all six test scans faster than all four handcrafted methods.

More broadly, greedy learning makes it practical to learn hundreds of iterations of an optimization algorithm for large-scale image reconstruction, with a convex training problem per iteration, memory independent of the number of iterations, and guarantees on the training problems. Because only the optimization algorithm is learned, the target of the reconstruction remains the minimizer of the prescribed objective, so such an algorithm can be trained once for a scanner, from simulations, and speed up penalized-likelihood reconstruction without changing what is reconstructed.

\FloatBarrier
\appendices

\section{Proof of Theorem~\ref{thm:rate}}\label{app:rate}

At a constrained minimizer $\xs$, the gradient $\gs=\nabla f(\xs)$ may not vanish, so the gradient step $z=\xs-\tau\lambda\gs$ with $\tau,\lambda>0$ can leave $\C$, although projecting it back onto $\C$ returns $\xs$. The Fenchel--Young loss does not penalize such outward moves, because it subtracts $\frac12\dist^2(z,\C)$, the squared distance that the projection onto $\C$ removes (Lemma~\ref{lem:fyshift}). Using this, Lemma~\ref{lem:gradstep} bounds a gradient step as in the unconstrained case, where it brings the iterate closer to $\xs$ by a fixed factor up to the error in the target $\xh$. Lemma~\ref{lem:cycle} averages that bound over the $N$ problems at each gradient iteration using Assumption~\ref{ass:gradfit} and carries it across the stochastic steps in between via Theorem~\ref{thm:descent}, reducing the error bound to a scalar recursion across gradient iterations. Solving this recursion with Lemma~\ref{lem:recur} then gives the convergence and linear rates in Theorem~\ref{thm:rate}(a)--(c).

\paragraph*{Notation across problems} Lemmas~\ref{lem:fyshift} and~\ref{lem:gradstep} below concern a single problem. To combine them over the $N$ training problems in Lemma~\ref{lem:cycle}, and to pass between componentwise convergence and the averaged training loss $\Ls_k$ in~\eqref{eq:stageloss}, we write stacked $N$-tuples in $\X^N$ in boldface and define
\[
\ip{\mathbf v}{\mathbf v'}_\omega:=\frac1N\sum_{j=1}^N\omega_j\ip{v_j}{v'_j},\quad \norm{\mathbf v}_\omega:=\ip{\mathbf v}{\mathbf v}_\omega^{1/2},
\]
using the weights $\omega_j>0$ of~\eqref{eq:ek}. With $\omega_{\min}:=\min_j\omega_j>0$ and $\bar\omega:=\frac1N\sum_{j=1}^N\omega_j$, every $\mathbf v=(v_1,\dots,v_N)\in\X^N$ satisfies
\begin{equation}\label{eq:normequiv}
\Bigl(\frac{\omega_{\min}}{N}\Bigr)^{1/2}\max_j\norm{v_j}\le\norm{\mathbf v}_\omega\le\bar\omega^{1/2}\max_j\norm{v_j},
\end{equation}
so convergence, linear convergence, or linear convergence to a neighborhood (Definition~\ref{def:linear}) in $\norm{\cdot}_\omega$ is equivalent to the corresponding componentwise convergence for all $j=1,\dots,N$. Below we set $\bx_k=(x_{1,k},\dots,x_{N,k})$, $\bxh_k=(\xh_{1,k},\dots,\xh_{N,k})$, $\bxs=(\xs_1,\dots,\xs_N)$, and $\bgs=(\lambda_1\gs_1,\dots,\lambda_N\gs_N)$ with $\gs_j:=\nabla f_j(\xs_j)$, so that the training error is $E_k=\frac12\norm{\bx_k-\bxh_k}_\omega^2$.

For a step size $t>0$, an unprojected gradient step $z=x-t\lambda\nabla f(x)$ on a single problem splits into $z=w+\nu$, with $w:=x-t\lambda(\nabla f(x)-\gs)$ and $\nu:=-t\lambda\gs$. Here $w$ contracts toward $\xs$ just as when $\gs=0$ in unconstrained optimization, while optimality of $\xs$ gives $\nu\in\NC(\xs)$. Lemma~\ref{lem:fyshift} bounds $\mFY(w+\nu;\xh)$ by $\frac12\norm{w-\xh}^2$ up to the target error $\xs-\xh$, and Lemma~\ref{lem:gradstep} combines this with the contraction of $w$.

\begin{lemma}[Upper bound on the Fenchel--Young loss]\label{lem:fyshift}
Let $\xh,\xs\in\C$, $w\in\X$, and $\nu\in\NC(\xs)$. Then
\begin{equation}\label{eq:fyshift}
\mFY(w+\nu;\xh)\le\tfrac12\norm{w-\xh}^2+\ip{\nu}{\xs-\xh}.
\end{equation}
\end{lemma}
\begin{proof}
Let $z_{\C}=\proj(w+\nu)$, so $\dist(w+\nu,\C)=\norm{w+\nu-z_{\C}}$. By~\eqref{eq:losses},
\[
\mFY(w+\nu;\xh)=\tfrac12\norm{(w-\xh)+\nu}^2-\tfrac12\norm{(w-z_{\C})+\nu}^2.
\]
Expanding both squares, the terms $\ip{\nu}{w}+\frac12\norm{\nu}^2$ cancel, leaving
\[
\mFY(w+\nu;\xh)=\tfrac12\norm{w-\xh}^2-\tfrac12\norm{w-z_{\C}}^2+\ip{\nu}{z_{\C}-\xh}.
\]
Writing $z_{\C}-\xh=(z_{\C}-\xs)+(\xs-\xh)$, we have $\ip{\nu}{z_{\C}-\xs}\le0$ since $z_{\C}\in\C$ and $\nu\in\NC(\xs)$. Dropping $-\frac12\norm{w-z_{\C}}^2\le0$ and $\ip{\nu}{z_{\C}-\xs}\le0$ gives~\eqref{eq:fyshift}.
\end{proof}

\begin{lemma}[Fenchel--Young loss of a gradient step]\label{lem:gradstep}
Let $f$ be twice continuously differentiable on a neighborhood of $\C$, and let $\xs$ minimize $f+\iota_{\C}$ with $\gs:=\nabla f(\xs)$. Suppose that $\mu\Id\preceq\lambda\nabla^2f(y)\preceq L\Id$ for some $\lambda>0$, $0<\mu\le L$, and all $y$ on the line segment between $x\in\C$ and $\xs$. Set $t=2/(\mu+L)$ and $\qbar=(L-\mu)/(L+\mu)\in[0,1)$. Then for every $\xh\in\C$, the unprojected gradient step $z:=x-t\lambda\nabla f(x)$ satisfies
\begin{equation}\label{eq:gradstep}
\mFY(z;\xh)\le\tfrac12\bigl(\qbar\norm{x-\xs}+\norm{\xh-\xs}\bigr)^2+t\lambda\norm{\gs}\norm{\xh-\xs}.
\end{equation}
\end{lemma}
\begin{proof}
Let $w:=x-t\lambda(\nabla f(x)-\gs)$ and $\nu:=-t\lambda\gs\in\NC(\xs)$, so that $z=w+\nu$. Writing $\nabla f(x)-\gs=\bar H(x-\xs)$ with $\bar H=\int_0^1\nabla^2f(\xs+\xi(x-\xs))\,\mathrm d\xi$ gives $w-\xs=(\Id-t\lambda\bar H)(x-\xs)$. Since $\bar H$ is symmetric and $\mu\Id\preceq\lambda\bar H\preceq L\Id$ by the bounds on the segment, the eigenvalues of $\Id-t\lambda\bar H$ lie in $[1-tL,1-t\mu]=[-\qbar,\qbar]$, so $\norm{w-\xs}\le\qbar\norm{x-\xs}$. By the triangle inequality, $\norm{w-\xh}\le\qbar\norm{x-\xs}+\norm{\xh-\xs}$. Applying Lemma~\ref{lem:fyshift} to $z=w+\nu$, with $\ip{\nu}{\xs-\xh}=t\lambda\ip{\gs}{\xh-\xs}\le t\lambda\norm{\gs}\norm{\xh-\xs}$ by the Cauchy--Schwarz inequality, gives~\eqref{eq:gradstep}.
\end{proof}

\begin{lemma}[Error bound between gradient iterations]\label{lem:cycle}
Under the hypotheses of Theorem~\ref{thm:rate}, let $t$ and $\qbar$ be as in Lemma~\ref{lem:gradstep}, with $\mu$ and $L$ from Assumption~\ref{ass:curv}. Define $\Delta_s:=\norm{\bx_{k_s}-\bxs}_\omega$, $\hat\Delta_s:=\norm{\bxh_{k_s}-\bxs}_\omega$, and $\psi_s:=2\hat\Delta_s+\sqrt{2t\norm{\bgs}_\omega\hat\Delta_s}$. Then for every $s\ge0$ and every $k$ with $k_s<k\le k_{s+1}$,
\begin{equation}\label{eq:cycle}
\norm{\bx_k-\bxs}_\omega\le\qbar\Delta_s+\psi_s,
\end{equation}
and in particular $\Delta_{s+1}\le\qbar\Delta_s+\psi_s$.
\end{lemma}
\begin{proof}
Fix $s\ge0$ and $k_s<k\le k_{s+1}$. Since $\bxh_i=\bxh_{k_s}$ for all $k_s\le i<k_{s+1}$, chaining Theorem~\ref{thm:descent} from $i=k-1$ down to $k_s$ and applying Assumption~\ref{ass:gradfit} at $k_s$ gives
\[
\norm{\bx_k-\bxh_{k_s}}_\omega^2\le\norm{\bx_{k_s+1}-\bxh_{k_s}}_\omega^2\le 2\Ls_{k_s}(\theta_{k_s})\le 2\Ls^{\mathrm g}_{k_s}(t).
\]
By Assumption~\ref{ass:curv}, Lemma~\ref{lem:gradstep} applies to each problem $j$ at $x_{j,k_s}$ with target $\xh_{j,k_s}$. Expanding the square in~\eqref{eq:gradstep} and averaging over $j=1,\dots,N$ with weights $\omega_j/N$, we bound the cross term and the last term by the Cauchy--Schwarz inequality,
\[
\begin{aligned}
\frac1N\sum_{j=1}^N\omega_j\norm{x_{j,k_s}-\xs_j}\norm{\xh_{j,k_s}-\xs_j}&\le\Delta_s\hat\Delta_s,\\
\frac1N\sum_{j=1}^N\omega_j\lambda_j\norm{\gs_j}\norm{\xh_{j,k_s}-\xs_j}&\le\norm{\bgs}_\omega\hat\Delta_s,
\end{aligned}
\]
to obtain $\Ls^{\mathrm g}_{k_s}(t)\le\frac12(\qbar\Delta_s+\hat\Delta_s)^2+t\norm{\bgs}_\omega\hat\Delta_s$. Combining this with the descent chain above and $\sqrt{\alpha^2+\beta}\le\alpha+\sqrt{\beta}$ ($\alpha,\beta\ge0$) yields
\[
\norm{\bx_k-\bxh_{k_s}}_\omega\le\sqrt{2\Ls^{\mathrm g}_{k_s}(t)}\le\qbar\Delta_s+\hat\Delta_s+\sqrt{2t\norm{\bgs}_\omega\hat\Delta_s}.
\]
The triangle inequality $\norm{\bx_k-\bxs}_\omega\le\norm{\bx_k-\bxh_{k_s}}_\omega+\hat\Delta_s$ gives~\eqref{eq:cycle}, and setting $k=k_{s+1}$ gives $\Delta_{s+1}\le\qbar\Delta_s+\psi_s$.
\end{proof}

\begin{lemma}[Scalar recursion]\label{lem:recur}
Let $(b_s)_{s\ge0}$ and $(\psi_s)_{s\ge0}$ be nonnegative sequences satisfying $b_{s+1}\le\qbar b_s+\psi_s$ for all $s\ge0$, with $\qbar\in[0,1)$ (taking $0^0:=1$ here and below).
\begin{enumerate}
\item[(i)] If $\psi_s\le\bar\psi$ for all $s\ge0$ for some $\bar\psi > 0$, then $b_s\le\qbar^s b_0+\bar\psi/(1-\qbar)$ for all $s\ge0$.
\item[(ii)] If $\psi_s\to0$, then $b_s\to0$.
\item[(iii)] If $\psi_s\le C_\psi\rho^s$ for all $s\ge0$ for some $C_\psi\ge0$ and $\rho\in[0,1)$, then for any $\sigma\in(\max\{\qbar,\rho\},1)$, we have $b_s\le C_b\sigma^s$ for all $s\ge0$, where $C_b:=b_0+C_\psi/(\sigma-\rho)$.
\end{enumerate}
\end{lemma}
\begin{proof}
Induction on $s$ gives $b_s\le\qbar^s b_0+\sum_{i=0}^{s-1}\qbar^{s-1-i}\psi_i$ for all $s\ge0$.
Part~(i) follows from $\psi_i\le\bar\psi$ and $\sum_{i=0}^{s-1}\qbar^{s-1-i}\le1/(1-\qbar)$.
For~(ii), since $(\psi_s)$ converges, it is bounded, so $(b_s)$ is bounded by~(i) and $\bar b:=\limsup_{s\to\infty}b_s<\infty$. Taking the $\limsup$ in $b_{s+1}\le\qbar b_s+\psi_s$ gives $\bar b\le\qbar\bar b$, forcing $\bar b=0$.
For~(iii), for $s\ge1$, bounding $\qbar<\sigma$ in the unrolled sum gives
\[
b_s\le\sigma^s b_0+C_\psi\sigma^{s-1}\sum_{i=0}^{s-1}\Bigl(\frac\rho\sigma\Bigr)^i\le\sigma^s b_0+\frac{C_\psi\sigma^{s-1}}{1-\rho/\sigma}=C_b\sigma^s,
\]
which also holds at $s=0$.
\end{proof}

\begin{proof}[Proof of Theorem~\ref{thm:rate}]
By~\eqref{eq:normequiv}, it suffices to prove each statement for $\bx_k$ converging to $\bxs$ in $\norm{\cdot}_\omega$. By Lemma~\ref{lem:cycle}, $\Delta_{s+1}\le\qbar\Delta_s+\psi_s$ for all $s\ge0$, and every $k\ge1$ satisfies $k_s<k\le k_{s+1}$ for $s=\lfloor(k-1)/m\rfloor$, where~\eqref{eq:cycle} gives $\norm{\bx_k-\bxs}_\omega\le\qbar\Delta_s+\psi_s$. Since $s\to\infty$ as $k\to\infty$ and $s+1\ge k/m$ (so $\sigma^s\le\sigma^{-1}(\sigma^{1/m})^k$ for any $\sigma\in(0,1)$), if $(\Delta_s)$ and $(\psi_s)$ both converge to $0$, both converge linearly to $0$, or both converge linearly to neighborhoods of $0$, then $(\bx_k)$ has the same convergence toward $\bxs$ (with zero radius when both radii vanish).

\emph{Part (a).} Here $\hat\Delta_s=\hat\Delta:=\norm{\bxh-\bxs}_\omega$ and $\psi_s=\psi:=2\hat\Delta+\sqrt{2t\norm{\bgs}_\omega\hat\Delta}$ are constant, and Lemma~\ref{lem:recur}(i) gives $\Delta_s\le\qbar^s\Delta_0+\psi/(1-\qbar)$; both $\psi$ and $\psi/(1-\qbar)$ vanish if $\bxh=\bxs$.

\emph{Part (b).} If $\xh_{j,k}\to\xs_j$ for all $j$, then $\hat\Delta_s\to0$ by~\eqref{eq:normequiv}, so $\psi_s\to0$, and Lemma~\ref{lem:recur}(ii) gives $\Delta_s\to0$.

\emph{Part (c).} If $\xh_{j,k}\to\xs_j$ linearly for all $j$, then $\norm{\bxh_k-\bxs}_\omega\le c\,\hat q^k$ for some $c\ge0$ and $\hat q\in[0,1)$ by~\eqref{eq:normequiv}. Thus $\hat\Delta_s\le c\,\hat q^{ms}$, so $\psi_s$ converges linearly to $0$ with rate $\rho:=\hat q^{m/2}\in[0,1)$, and Lemma~\ref{lem:recur}(iii) gives linear convergence of $\Delta_s$ to $0$.
\end{proof}
\section{Proof of Corollary~\ref{cor:pet}}\label{app:cor}
\paragraph*{Positive definiteness} Fix $j$ and drop the index. Let $\tilde x=x+\frac\epsilon2\one>0$ on $\C$, so that $S(x)$ is~\eqref{eq:rdp} with $\epsilon=0$ evaluated at $\tilde x$. Since the neighborhoods of the $26$ nearest neighbors (Section~\ref{sec:protocol}) and the weights $w_{pq}=w_{qp}$ are symmetric, \cite[eq.~(8)]{nuyts2002} and \cite[eq.~(7)]{ahn2003} give, for $x\in\C$ and $z\in\X$,
\begin{equation}\label{eq:hess}
\begin{split}
z^\top\nabla^2f(x)z={}&\sum_b\frac{y_b(Az)_b^2}{(Ax+r)_b^2}\\
&+8\beta\sum_{\{p,q\}}\frac{c_{pq}(\tilde x_qz_p-\tilde x_pz_q)^2}{\phi_{pq}(x)^3},
\end{split}
\end{equation}
where the second sum runs over unordered neighbor pairs $\{p,q\}$, with $c_{pq}=w_{pq}\kappa_p\kappa_q>0$ and $\phi_{pq}(x)=x_p+x_q+\gamma\lvert x_p-x_q\rvert+\epsilon\ge\epsilon$. Neither term is positive definite in general: the first vanishes whenever $(Az)_b=0$ on all bins with $y_b>0$~\cite[Sec.~18.2.3]{fesslerbook}, and the second vanishes along $z=t\tilde x$. If $z^\top\nabla^2f(x)z=0$, both sums vanish, as both are nonnegative, meaning that for the regularizer term, $z_p/\tilde x_p=z_q/\tilde x_q$ for all neighbor pairs, and as the neighborhood graph is connected on the FOV, $z=t\tilde x$ for some $t\in\R$. For the data-fidelity term, since $A^\top y\ne0$, some bin $b$ has $y_b>0$ and $(A\one)_b>0$, and so $\lvert(Az)_b\rvert=\lvert t\rvert(A\tilde x)_b\ge\lvert t\rvert\frac\epsilon2(A\one)_b$, so the first sum vanishes only if $t=0$, i.e., $z=0$. Hence $\nabla^2f$ is positive definite on $\C$, and $f$ is strictly convex there. Coercivity of $F$ on $\C$ (from $a>0$ and $S\ge0$~\cite[Sec.~II-A]{ahn2003}) and strict convexity yield a unique minimizer $\xs$, giving Assumption~\ref{ass:curv}(i) together with Section~\ref{sec:problem}.

\paragraph*{Boundedness and curvature bounds} Because the smallest eigenvalue of $\nabla^2f_j(t\one)$ tends to zero as $t\to\infty$, obtaining $\mu>0$ requires restricting to bounded sets. Fixed targets satisfy $\norm{\bxh_{k+1}-\bxh_k}_\omega=0$, while linearly converging ones satisfy $\norm{\bxh_k-\bxs}_\omega\le c\,\hat q^k$ for $\hat q\in[0,1)$ by~\eqref{eq:normequiv}, giving $\norm{\bxh_{k+1}-\bxh_k}_\omega\le c(1+\hat q)\hat q^k$ by the triangle inequality. In either case, $\sum_{i=0}^\infty\norm{\bxh_{i+1}-\bxh_i}_\omega<\infty$, so $(\bxh_k)$ is bounded in $\norm{\cdot}_\omega$. Moreover, Theorem~\ref{thm:descent} gives $\norm{\bx_{i+1}-\bxh_i}_\omega\le\norm{\bx_i-\bxh_i}_\omega$, hence $\norm{\bx_{i+1}-\bxh_{i+1}}_\omega-\norm{\bx_i-\bxh_i}_\omega\le\norm{\bxh_{i+1}-\bxh_i}_\omega$ by the triangle inequality. Summing from $i=0$ to $k-1$ gives
\[
\norm{\bx_k-\bxh_k}_\omega\le\norm{\bx_0-\bxh_0}_\omega+\sum_{i=0}^\infty\norm{\bxh_{i+1}-\bxh_i}_\omega<\infty,
\]
so $(\bx_k)$ is also bounded in $\norm{\cdot}_\omega$. By~\eqref{eq:normequiv}, $(x_{j,k})_{k\ge0}$ is bounded for each $j$, and so there exists $R_j\ge0$ such that all iterates $x_{j,k}\in\C$ lie in the compact convex set $U_j:=\{x\in\C:\norm{x-\xs_j}\le R_j\}$. Since $f_j$ is twice continuously differentiable on a neighborhood of $\C$ and $\nabla^2f_j$ is positive definite on $\C$, continuity on the compact set $U_j$ gives $0<\mu_j\Id\preceq\lambda_j\nabla^2f_j(x)\preceq L_j\Id$ on $U_j$, so Assumption~\ref{ass:curv}(ii) holds with $\mu=\min_j\mu_j$ and $L=\max_jL_j$. \qed

\section*{Acknowledgment}
The authors used Claude (Anthropic) in the following ways. It edited text drafted by the authors. The authors had proved the convergence results in the case without the constraint, and AI proposed Lemma~\ref{lem:fyshift} and a proof (which was changed by the authors) which extends Theorem~\ref{thm:rate} to the projection onto~$\C$. It also assisted with the proof of Corollary~\ref{cor:pet}, and helped restructure the proof of Theorem~\ref{thm:rate} in Appendix~\ref{app:rate} into Lemmas~\ref{lem:fyshift}--\ref{lem:recur}. It wrote the code that draws Figures~\ref{fig:overview}--\ref{fig:recons}. No data or results in the figures were generated by AI. The authors checked all AI-assisted content, including every proof, and take full responsibility for it.

\bibliographystyle{IEEEtran}
\bibliography{references}

\end{document}